\documentclass[conference]{IEEEtran}

\usepackage[T1]{fontenc}
\usepackage{tikz}
\usetikzlibrary{positioning,calc,decorations.pathreplacing,calligraphy}

\IEEEoverridecommandlockouts
\usepackage{cite}
\usepackage{amsmath,amssymb,amsfonts}
\usepackage{algorithmic}
\usepackage{tikz}
\usepackage{graphicx}

\usetikzlibrary{
    positioning,
    calc,
    arrows.meta,
    decorations.pathmorphing,
    backgrounds,
    fit
}

\usepackage{textcomp}
\usepackage{xcolor}
\usepackage{float}
\def\BibTeX{{\rm B\kern-.05em{\sc i\kern-.025em b}\kern-.08em
    T\kern-.1667em\lower.7ex\hbox{E}\kern-.125emX}}
\begin{document}

\title{PROTEUS: Towards an Optical Wireless Underwater Communication Protocol
}

\author{\IEEEauthorblockN{Ivar Bjørgo Saksvik}
\IEEEauthorblockA{\textit{Department of Mechanical, Electronic} \\ \textit{and Chemical Engineering} \\
\textit{Oslo Metropolitan University}\\
Oslo, Norway \\
Ivarsaks@oslomet.no}
\and
\IEEEauthorblockN{Vahid Hassani}
\IEEEauthorblockA{\textit{Department of Mechanical, Electronic} \\ \textit{and Chemical Engineering} \\
\textit{Oslo Metropolitan University}\\
Oslo, Norway \\
Vahidhas@oslomet.no}

}

\maketitle

\begin{abstract}
Optical wireless underwater communication (OWUC) currently lacks an open communication standard. As a result, optical modems often function as wireless adapters that forward the communication stack from a wired cable (e.g., Ethernet/IP packets), resulting in unnecessary protocol overhead. To address this, we present PROTEUS, a lightweight physical- and data-link-layer protocol for point-to-point (P2P) optical links. PROTEUS consists of a small 15-byte total frame overhead and supports user data of up to 1 KB. We validate the protocol through sea trials of LED-based optical modems in the Oslofjord, Norway, where a 1 MB file was transmitted between a static and a moving platform at 2 Mbps. PROTEUS does not claim any novel protocol mechanisms. Rather, it reuses framing conventions common to existing digital communication protocols and represents, to the best of the authors' knowledge, the first effort toward an OWUC protocol in the current literature.
\end{abstract}

\section{Introduction}

Since the early 2000s, optical wireless underwater communication has attracted growing interest in the maritime community as a high-bandwidth solution over short distances (typically tens of meters) \cite{Trondheimfjord, Saksvik, Ifremer, Mandar}. Currently, there are several academic and commercial optical modems, but no open communication standard yet exists, in contrast to the acoustic underwater standards, JANUS \cite{Janus} and Phorcys \cite{Phorcys}. In its absence, optical modems operate as wireless adapters that forward traffic from a wired interface, usually an Ethernet or serial cable, across the water channel. To the end-devices, the link appears as an ordinary wired connection. For instance, \cite{Optocomm} demonstrated a 10BASE-T Ethernet-based optical modem by superimposing its physical layer onto an LED source, and the modem in \cite{Robust} used a similar approach to transmit Manchester-coded UDP packets for video streaming between two modems. In \cite{Aqua-fi}, the Point-to-Point Protocol (PPP), originally developed for IP traffic over serial links, was used to transmit packets from a UART interface across a water tank. An optical modem forwarding data from an Ethernet cable typically relies on the IEEE 802.3 Ethernet standard at the data-link layer and UDP/IP or TCP/IP at the network and transport layers respectively. While these well-known networking stacks from terrestrial communication impose no fundamental difficulties on the optical link (assuming alignment is relaxed), their overheads are intended for multi-user networking rather than P2P links with two known endpoints. IEEE 802.3 frames allocate 12 bytes for MAC addresses, and IPv4 headers add a further 20 bytes for IP addresses. These fields carry little useful information in a two-node optical link but must nonetheless be transmitted, received, and validated. Two further inconveniences arise from reusing terrestrial standards over an optical underwater channel. First, the IEEE 802.3 MAC layer accesses the wired cable interface using carrier sense multiple access with collision detection (CSMA/CD), but it does not extend medium access across the optical hop. Second, the synchronous Ethernet protocol requires the transmit clock to be embedded in the physical layer and recovered at the receiver. For the IEEE 802.3 10BASE-T Ethernet standard, the physical layer is specified by Manchester line coding that consumes 50 $\%$ of the optical bandwidth. 
\begin{figure*}[t]
\centering
\begin{tikzpicture}[
  font=\small,
  box/.style={
    draw,
    rounded corners=1.4pt,
    minimum height=8mm,
    inner xsep=3mm,
    align=center
  },
  pre/.style={box, fill=yellow!10},
  sfd/.style={box, fill=yellow!10},
  hdr/.style={box, fill=blue!7},
  ctrl/.style={box, fill=green!8},
  crc/.style={box, fill=green!8},
  payload/.style={box, fill=black!8},
  brace/.style={decorate, decoration={brace, amplitude=4pt}}
]

\node[pre] (preamble) {PREAMBLE\\(4 B)};
\node[sfd, right=1.5mm of preamble] (sfdfield) {SOF\\(1 B)};
\node[hdr, right=1.5mm of sfdfield] (ver)  {VER\\(1 B)};
\node[hdr, right=1.5mm of ver]      (type) {TYPE\\(1 B)};
\node[hdr, right=1.5mm of type]     (src)  {SRC\\(1 B)};
\node[hdr, right=1.5mm of src]      (dst)  {DST\\(1 B)};
\node[hdr, right=1.5mm of dst]      (len)  {LEN\\(2 B)};
\node[payload, right=1.5mm of len, minimum width=45mm] (payloadf) {PAYLOAD\\($1000$ B)};
\node[crc, right=1.5mm of payloadf] (crc16){CRC-32\\(4 B)};

\draw[brace] ($(preamble.north west)+(0,4mm)$) -- ($(sfdfield.north east)+(0,4mm)$)
  node[midway, above=3mm] {Synchronization};

\draw[brace] ($(ver.north west)+(0,4mm)$) -- ($(len.north east)+(0,4mm)$)
  node[midway, above=3mm] {Header};

\draw[brace] ($(payloadf.north west)+(0,4mm)$) -- ($(payloadf.north east)+(0,4mm)$)
  node[midway, above=3mm] {User data};

\draw[decorate,decoration={brace,mirror}] ($(ver.south west)+(0,-2mm)$) -- ($(crc16.south east)+(0,-2mm)$)
  node[midway, below=3mm] {Protected by CRC};

\end{tikzpicture}

\caption{Proposed OWUC link-layer frame structure with synchronization, header, payload, and CRC.}
\label{fig:owuc_frame}
\end{figure*}
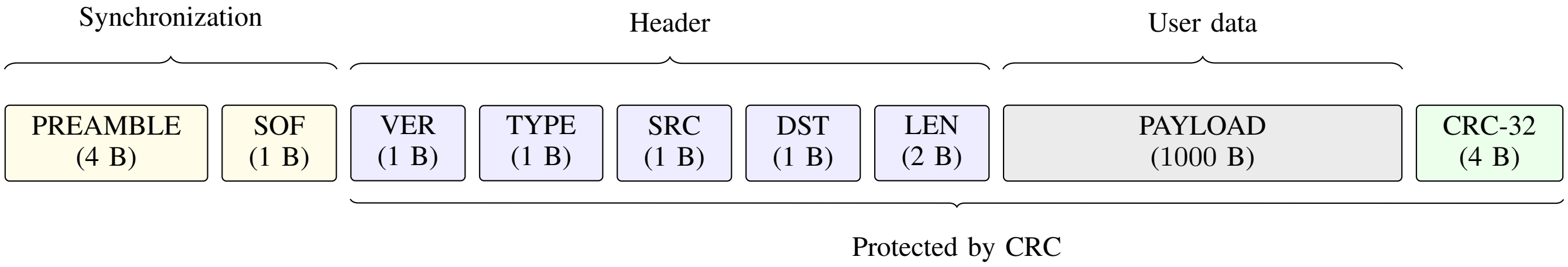
In this paper, we propose a step toward a common protocol for optical underwater modems that is tailored to the applications of OWUC. The proposed protocol contributes the following:
A small packet format with a fixed 15-byte overhead, compared with approximately 46 bytes for an Ethernet/IPv4/UDP stack or 58 bytes with Ethernet/IPv4/TCP. The payload field for user data supports up to 1000 bytes for video stream compatibility. A simple MAC layer based on carrier sense, where each modem determines medium access from the received signal energy at the photodetector. The current version of PROTEUS does not consider multiple access networks because the majority of experimental and commercial modems are intended for P2P communication and we view the P2P link as the most pressing standardization gap.
\section{PROTEUS}
\subsection{Physical layer}
  The physical layer in LED-based OWUC is constrained by non-coherent intensity modulation and direct detection (IM/DD). The modulation format in PROTEUS is non-return-to-zero on-off-keying (NRZ-OOK), also known as 2-level pulse amplitude modulation (2-PAM). One of its benefits is that the waveform can be generated digitally and the light source driver can be modulated by a single FPGA/microcontroller GPIO pin. On the receiver end, NRZ-OOK amplitude modulation is compatible with photon-counting photodetectors e.g., silicon photomultipliers (SiPMs) and photomultiplier tubes (PMTs) that are exploited for detecting weak light signals \cite{Farr, Ifremer, Saksvik}. PROTEUS does not predefine frequency bands at the physical layer, but typical operating frequencies in LED-based OWUC are expected in the range of 0.1-10 MHz.  
\subsection{Synchronization}
The frame structure of the PROTEUS packet begins with a 32-bit preamble consisting of a repeated alternating bit pattern $0x55$ $0x55$ $0x55$ $0x55$ which allows the receiver to adapt for amplitude tracking and sampling timing. A start-of-frame delimiter (SOF) follows the preamble with the unique pattern $0x7E$ that breaks the repeating $0x55$ sequence.
\subsection{Header}
Following the synchronization fields, each packet contains a fixed header that defines how the payload should be interpreted. The VER field specifies the version of the protocol used for encoding the frame. The current version is $0x01$. 
The TYPE field is a one byte descriptor of the data that is sent. Common payload types include sensor data ($0x10$), control commands ($0x20$), and video frames ($0x30$). This field may also be defined by the user. The LEN field specifies the size of the payload in bytes. One byte each is allocated for source and destination addresses, allowing up to 256 unique nodes. While the proposed framework does not consider a shared multiple access network, addressing fields are intended for situations where one node will talk with several nodes consecutively, for example, a fixed subsea node that is encountered by multiple moving platforms over time. 
\subsection{Payload and cyclic redundancy check}
A maximum of 1000 bytes of payload data can be transmitted within a Proteus packet. Larger payloads are intended for connectionless streaming of data e.g. video frames. The header and payload are protected by a 32-bit cyclic redundancy check (CRC) for error detection. The CRC is computed following IEEE 802.3 using the generator polynomial
\begin{equation}
\begin{split}
G(x) = &x^{32} + x^{26} + x^{23} + x^{22} + x^{16} + x^{12} + x^{11} + \\ &x^{10} + x^{8} + x^{7} + x^{5} + x^{4} + x^{2} + x + 1,
\end{split}
\end{equation}
which corresponds to the hexadecimal representation $0x04C11DB7$. The CRC register is initialized to $0xFFFFFFFF$. Input data bits are processed in reflected (least-significant bit first) order, and the final CRC value is also reflected. A final XOR operation with $0xFFFFFFFF$ is applied before transmission. The CRC is computed over all fields from the \texttt{VER} field through the \texttt{PAYLOAD} field. The \texttt{PREAMBLE} and \texttt{SOF} fields are excluded from the CRC computation. 
 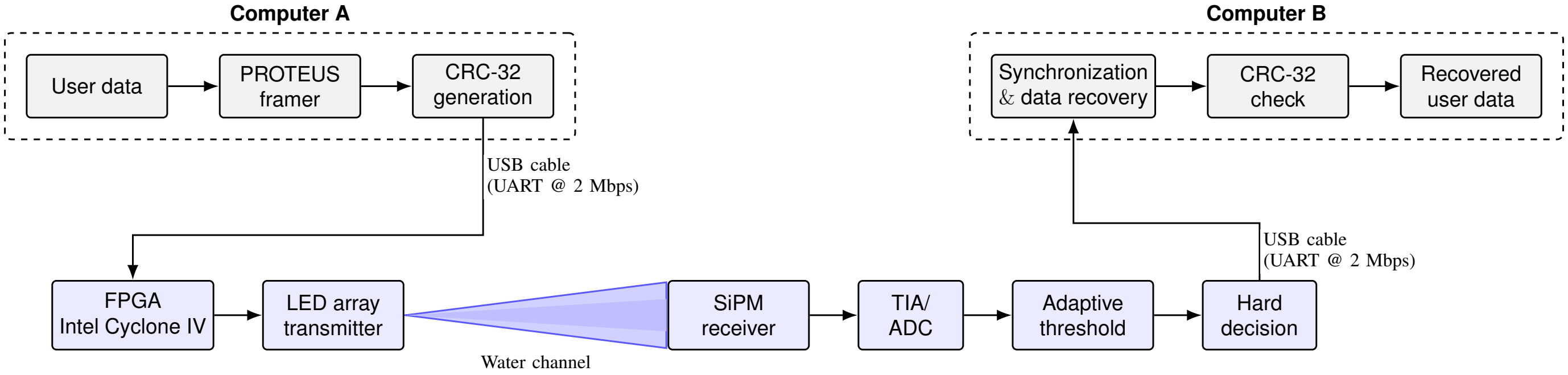
\begin{figure*}[!t]
    \centering
    \resizebox{\textwidth}{!}{%
    \begin{tikzpicture}[
        font=\sffamily,
        block/.style={
            draw,
            rounded corners=2pt,
            thick,
            minimum width=2.35cm,
            minimum height=1.05cm,
            align=center,
            fill=gray!10
        },
        hwblock/.style={
            draw,
            rounded corners=2pt,
            thick,
            minimum width=2.35cm,
            minimum height=1.15cm,
            align=center,
            fill=blue!8
        },
        computerbox/.style={
            draw,
            dashed,
            rounded corners=3pt,
            thick,
            inner sep=0.35cm
        },
        arrow/.style={
            -{Latex[length=2.5mm]},
            thick
        },
        waveform/.style={
            thick
        }
    ]


    \node[block] (txdata)
        {User data};

    \node[block, right=0.85cm of txdata] (framer)
        {PROTEUS\\framer};

    \node[block, right=0.85cm of framer] (crcgen)
        {CRC-32\\generation};

    \draw[arrow] (txdata) -- (framer);
    \draw[arrow] (framer) -- (crcgen);

    \node[
        computerbox,
        fit=(txdata)(framer)(crcgen),
        label={
            above:
            \bfseries Computer A
        }
    ] (txcomputer) {};


    \node[
        block,
        right=7.3cm of crcgen
    ] (crccheck)
        {Synchronization\\ $\&$ data recovery};

    \node[
        block,
        right=0.85cm of crccheck
    ] (deframer)
        {CRC-32\\check};

    \node[
        block,
        right=0.85cm of deframer
    ] (rxdata)
        {Recovered\\user data};

    \draw[arrow] (crccheck) -- (deframer);
    \draw[arrow] (deframer) -- (rxdata);

    \node[
        computerbox,
        fit=(crccheck)(deframer)(rxdata),
        label={
            above:
            \bfseries Computer B
        }
    ] (rxcomputer) {};


    \node[
        hwblock,
        below=2.7cm of txdata,
        xshift=0.6cm
    ] (txbuffer)
        {FPGA\\Intel Cyclone IV};

    \node[
        hwblock,
        right=0.8cm of txbuffer
    ] (led)
        {LED array\\transmitter};

    \node[
        hwblock,
        right=4.4cm of led
    ] (sipm)
        {SiPM\\receiver};

    \node[
        hwblock,
        right=0.8cm of sipm,
        minimum width=1.75cm
    ] (adc)
        {TIA/\\ADC};

    \node[
        hwblock,
        right=0.8cm of adc
    ] (threshold)
        {Adaptive\\threshold};

    \node[
        hwblock,
        right=0.8cm of threshold,
        minimum width=1.9cm
    ] (decision)
        {Hard \\decision};

    \draw[arrow] (txbuffer) -- (led);
    \draw[arrow] (sipm) -- (adc);
    \draw[arrow] (adc) -- (threshold);
    \draw[arrow] (threshold) -- (decision);


    \draw[arrow]
        (crcgen.south)
        -- ++(0,-1.95cm)
        node[
            midway,
            right,
            font=\small,
            align=left,
            fill=white,
            inner sep=1.5pt
        ] {USB cable\\(UART @ 2 Mbps)}
        -| (txbuffer.north);


    \draw[arrow]
        (decision.north)
        -- ++(0,0.95cm)
        node[
            midway,
            right,
            font=\small,
            align=left,
            fill=white,
            inner sep=1.5pt
        ] {USB cable\\(UART @ 2 Mbps)}
        -| (crccheck.south);


    \node[
        align=center,
        below=0.55cm of $(led.east)!0.5!(sipm.west)$,
        font=\small
    ] {Water channel};


    \begin{scope}[on background layer]

        \path[
            draw=blue!65,
            thick,
            fill=blue!18
        ]
            ($(led.east)+(0.02cm,0)$)
            --
            ($(sipm.west)+(-0.02cm,0.55cm)$)
            --
            ($(sipm.west)+(-0.02cm,-0.55cm)$)
            -- cycle;

        \path[
            draw=none,
            fill=blue!25
        ]
            ($(led.east)+(0.02cm,0)$)
            --
            ($(sipm.west)+(-0.02cm,0.27cm)$)
            --
            ($(sipm.west)+(-0.02cm,-0.27cm)$)
            -- cycle;

    \end{scope}
    \end{tikzpicture}%
    }
    \caption{End-to-end PROTEUS communication architecture}
    \label{fig:proteus_architecture}
\end{figure*}
\subsection{Medium Access}

PROTEUS uses a simple carrier-sense rule for medium access, similar to that proposed and validated in the AquaOptical modem \cite{Robust}. The channel is declared busy whenever the received signal energy exceeds a threshold set above the ambient noise floor. A node with a pending frame senses the channel. If idle, it transmits; if the channel is busy, it waits until the channel returns to idle and then transmits. The required idle interval after detecting a frame is $T_{i}=20~\mu s$ to let the front-end photodetector settle before transmission. Due to the difficulty of separating reflected and backscattered transmit light from a collision, we do not monitor the channel while transmitting a PROTEUS frame. This approach introduces the possibility of simultaneous transmissions if a node falsely declares the channel idle. Beam misalignment can, for example, prevent a node from detecting an ongoing remote transmission, causing it to interpret the channel as available and transmit over the existing frame. Since the channel is not monitored during transmission, such events cannot be detected as they occur and are only inferred afterward from a CRC fail or missing acknowledgment. We accept this tradeoff given the intended two-node link, where a misalignment event corrupts at most the frame in progress rather than causing contention across a larger optical network.
 \section{Experimental Results}
\begin{figure}[h]
    \centering
    \includegraphics[width=7.3cm]{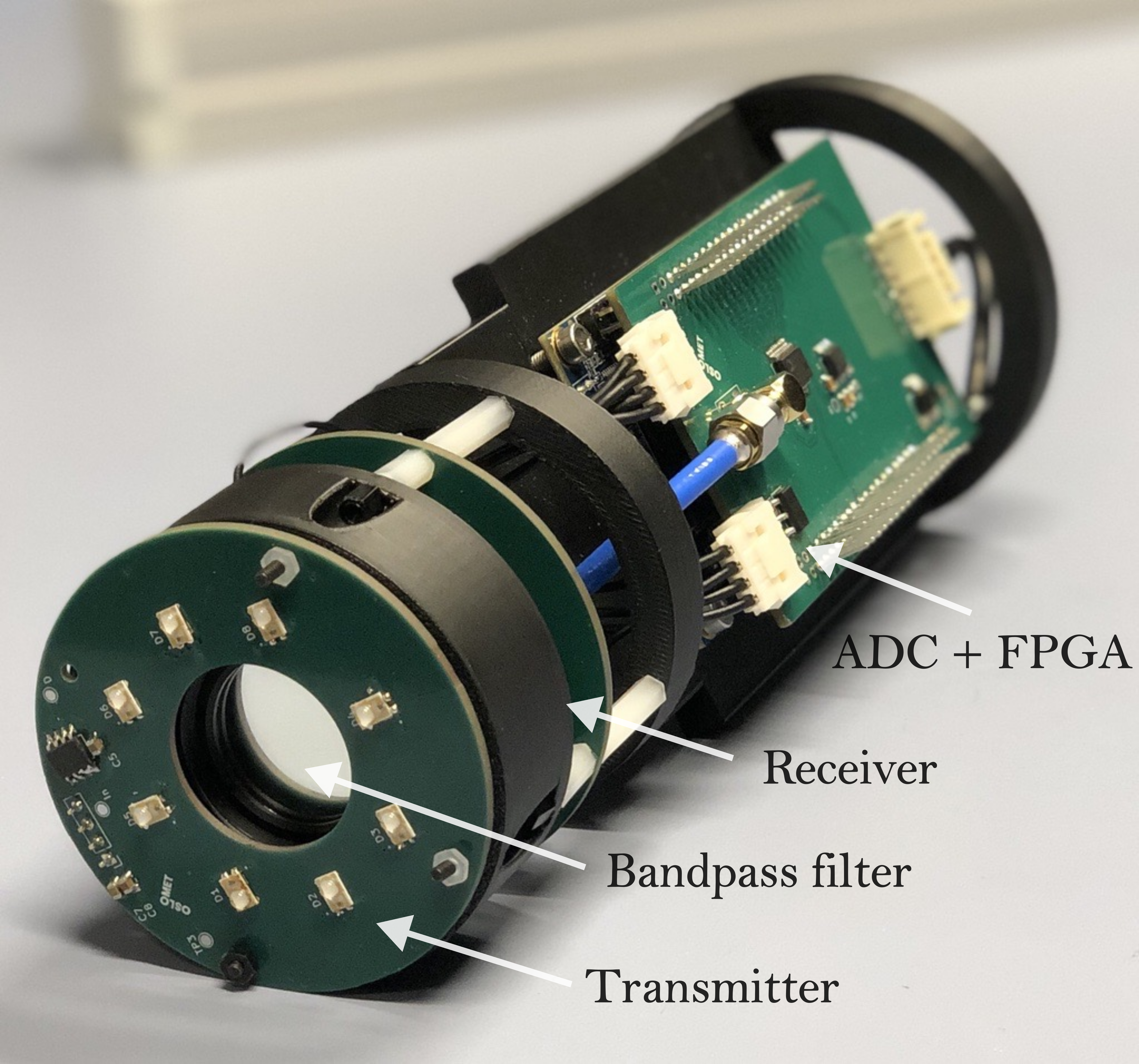}
    \caption{Optical modem developed at Oslomet Oceanlab}
    \label{fig:modem}
\end{figure}

\begin{figure}[h]
    \centering
    \includegraphics[width=6.2cm]{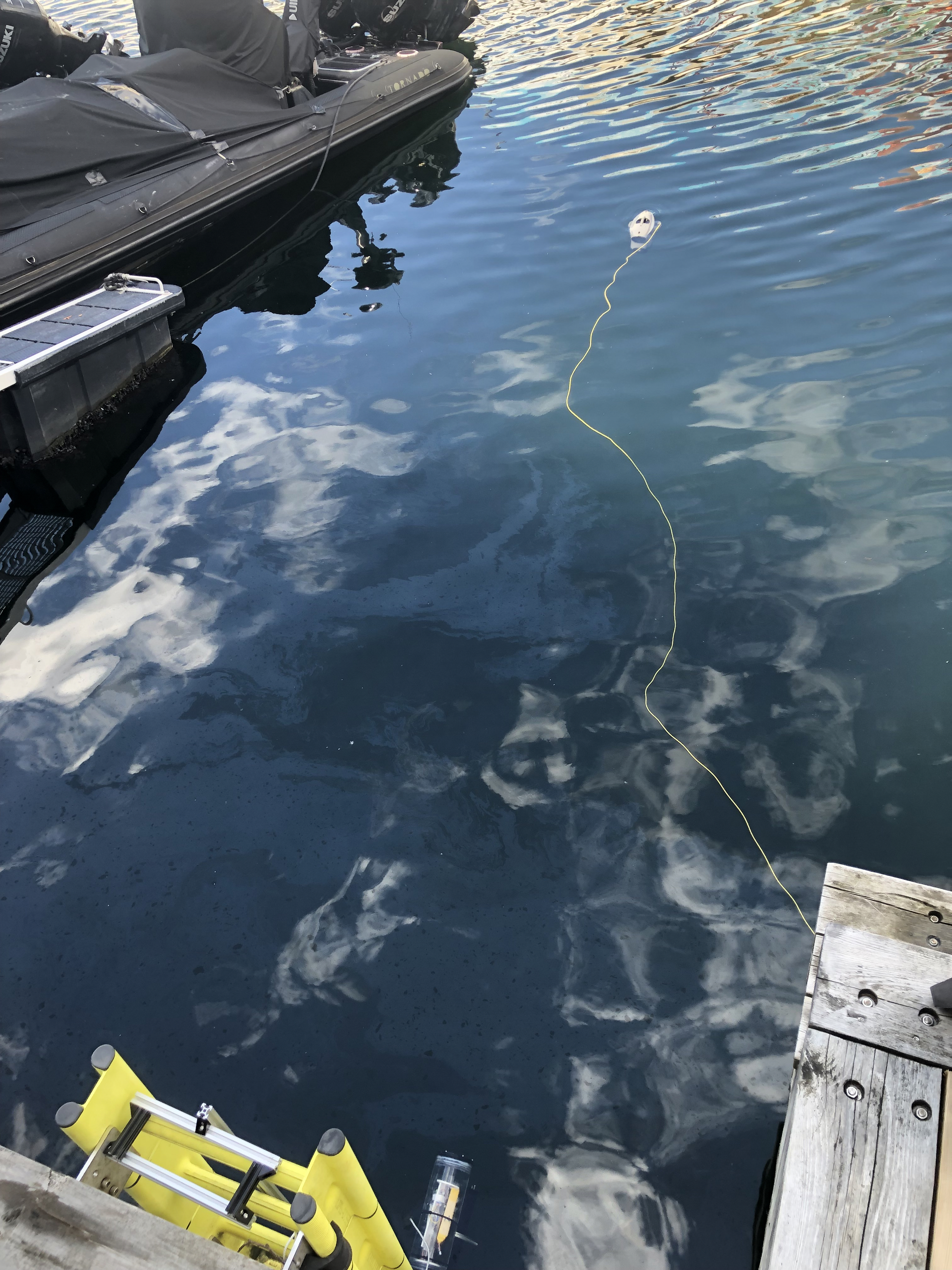}
    \caption{Experimental site in Oslofjord, Norway. The enclosure attached to the ladder contains electronics and the receiver computer, while the optical modem is submerged beneath it}
    \label{fig:oslofjord}
\end{figure}

\begin{figure}[h]
    \centering
    \includegraphics[width=8.5cm]{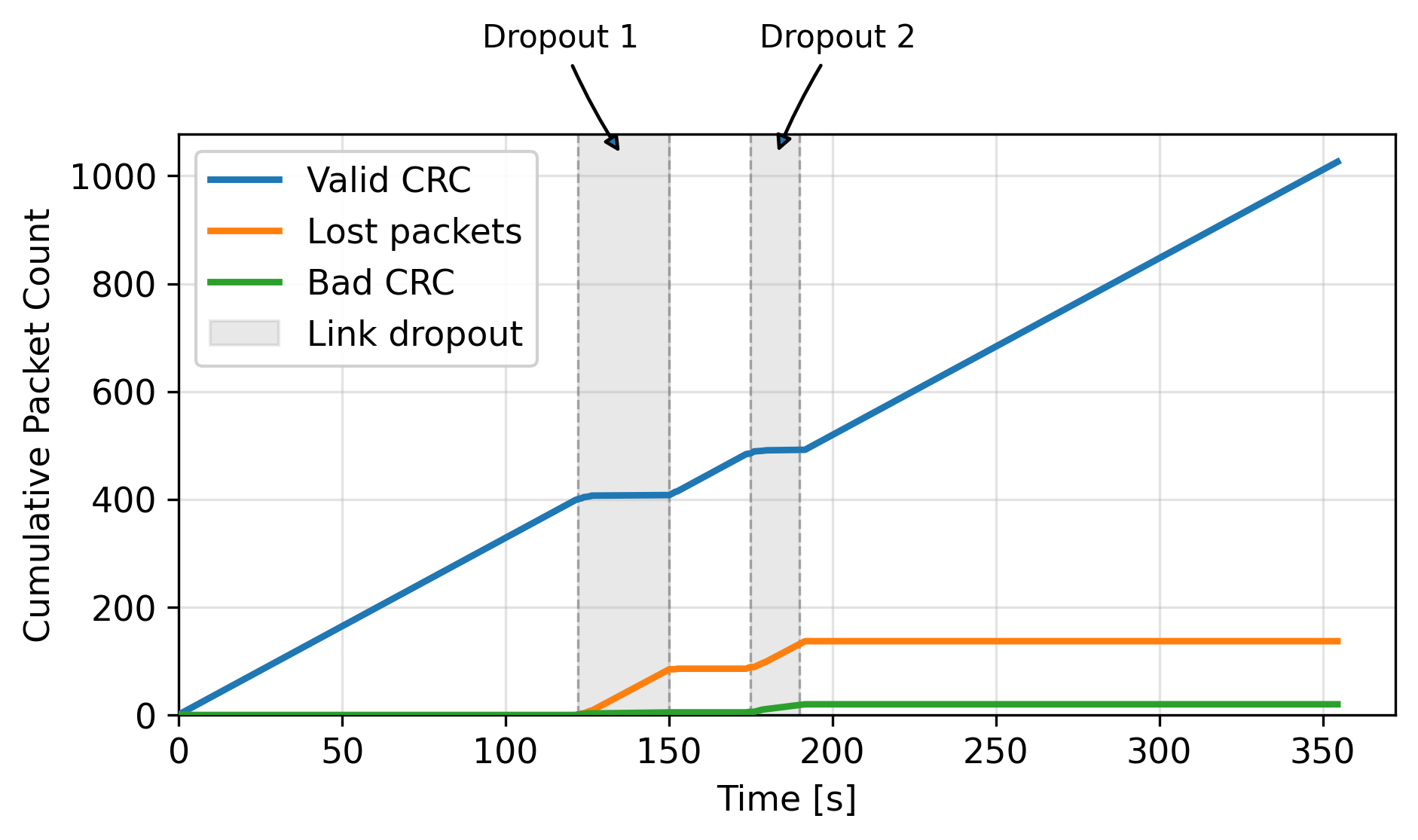}
    \caption{Packet statistics}
    \label{fig:stats}
\end{figure}

\begin{figure}[h]
    \centering
    \includegraphics[width=8.5cm]{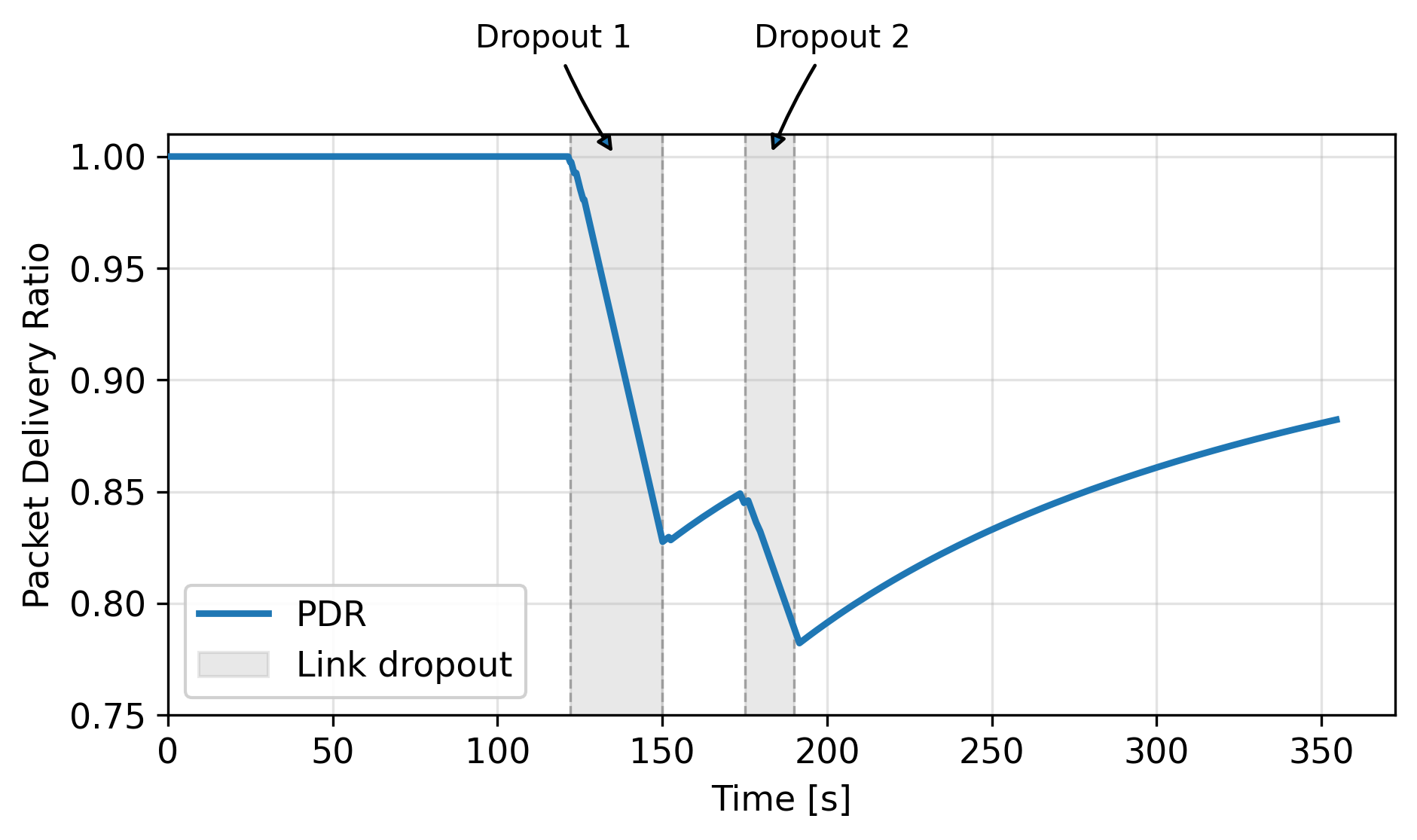}
    \caption{Packet delivery ratio}
    \label{fig:PDR}
\end{figure}

 Transmission of PROTEUS packets has been validated by the optical modem developed in \cite{Saksvik} and is illustrated in figure \ref{fig:modem}. The modem consists of a 450 nm blue LED array, transmitting at $\approx$ 8 W and an Onesemi MICROFC 30035 silicon photomultiplier (SiPM) receiver. The analog waveform from the SiPM is digitized by an 8-bit, 100 Msps ADC and passed through a hard slicer, derived from an exponential moving average threshold, to demodulate the raw NRZ-OOK waveform. However, LED and SiPM rise/fall times result in a low-pass filter behavior that distorts the symbol width, so the slicer output alone does not give reliable bit boundaries for data recovery. This raw bitstream is forwarded to a Raspberry Pi 4B over a USB 2.0 cable via a UART-based interface. Timing and data recovery is instead performed on the computer side. The UART receiver oversamples the incoming line (typically 16×) to detect the falling edge of the UART start bit and schedule sampling near the center of each subsequent bit \cite{UART}. Synchronization is re-established for every byte using the falling edge of the mandatory start bit. The UART start and stop bits also force a signal transition at least once per byte that limits long runs of identical symbols, at a cost of 20 $\%$ overhead.
\newline
To evaluate PROTEUS, sea trials in Oslofjord, Norway were conducted, in which one modem was attached to a Blueeye X3 Pro remotely operated vehicle (ROV), while its counterpart was submerged on a fixed platform (see figure \ref{fig:oslofjord}). The experimental site was located inside a harbor with increased levels of water turbidity, resulting in low transmission ranges. Additionally, the experiments were carried out during daytime with solar radiation noise, which further limited the performance of the SiPM receiver. During the experiment, 1000 PROTEUS packets each containing a 1000 B payload were transmitted with a transmission interval gap of 300 $ms$. Figure \ref{fig:stats} and \ref{fig:PDR} illustrates the packet statistics and the packet delivery ratio (PDR) as recorded by the receiving computer respectively.
\newline
During the first 130 s of operation, all packets were successfully received (PDR = 1.0). Beam misalignment caused two brief optical dropouts, at approximately 140–150 s and 175–195 s. During these intervals, the packet loss increased. Only a small number of CRC-invalid packets were observed in the second dropout, indicating that failures were primarily caused by complete packet loss rather than poor detection. Once alignment was restored after the dropouts, packet reception resumed and the PDR recovered to approximately 88 $\%$ by the end of transmission.

 \section{Discussion}
The proposed protocol is not intended to provide interoperability between arbitrary optical modems, since interoperability at the physical layer is constrained by optical wavelength. Modems may operate in the ultraviolet (200–400 nm), blue (450–495 nm), or green (495–570 nm) bands. Instead, the protocol defines a simple link-layer framework for cooperating nodes that share a common optical PHY. Forward error correction (FEC) is intentionally left out of the present specification. The appropriate coding scheme depends on the deployment scenario. Block codes such as Reed–Solomon (RS) have been proposed to recover smaller/random errors \cite{RS, LDPC, Mandar}, but they perform poorly with the long burst errors that arise from misalignment dropouts as seen from the sea-trial results in fig. \ref{fig:PDR}. In a misalignment event, data recovery starts to transition from a FEC problem to a retransmission problem, since the number of consecutively lost symbols, and often entire packets, may exceed the correction capability of conventional block and convolutional codes. Rateless coding such as the Luby Transform (LT) has been proposed as a promising solution for correcting larger burst errors in \cite{Mandar}. A designated FEC scheme may be specified in a future revision.

\section{Conclusion}
We have proposed PROTEUS, a lightweight physical- and data-link-layer protocol for optical wireless underwater communication, designed for point-to-point links between two optical modems. By replacing a conventional Ethernet/IP stack with a fixed 15-byte total frame overhead, PROTEUS reduces per-packet overhead while being simple to implement on embedded hardware. The protocol was validated through sea trials in Oslofjord, Norway, transmitting a 1 MB file between a static and a moving platform. Future work will address forward error correction and receiver detection design for synchronization and data recovery at the FPGA level, as well as extending validation to scenarios involving medium access contention during dropouts.

\end{document}